\pdfoutput=1
\documentclass[aps,prx,reprint,amsmath,amssymb,floatfix,
               superscriptaddress,nofootinbib,longbibliography]{revtex4-2}

\usepackage{graphicx}
\usepackage{booktabs}
\usepackage{xcolor}
\usepackage{bm}
\usepackage[colorlinks=true,linkcolor=blue,citecolor=blue,urlcolor=blue]{hyperref}

\newcommand{\tauT}{\tau T^{\tau\tau}}
\newcommand{\Rloc}{\tilde{\mathcal{R}}}
\newcommand{\MUSIC}{\textsc{MUSIC}}

\makeatletter
\newcommand{\shaderow}{\noalign{\vbox to\z@{\hbox{\color{black!10}%
  \vrule \@width\hsize \@height\z@
         \@depth\dimexpr\ht\@arstrutbox+\dp\@arstrutbox\relax}\vss}}}
\begin{document}

\title{Physics-Informed Neural Operator Surrogate for
       3+1D Viscous Hydrodynamic Evolution of the Quark-Gluon Plasma}
\author{Seungjun Lee}
\email{slee19@bnl.gov}
\affiliation{Computing and Data Sciences Directorate, Brookhaven National
             Laboratory, Upton, New York 11973, USA}
\author{Bj\"orn Schenke}
\affiliation{Physics Division, Brookhaven National Laboratory,
             Upton, New York 11973, USA}
\author{Chun Shen}
\affiliation{Department of Physics and Astronomy, Wayne State University,
             Detroit, Michigan 48201, USA}
\author{Yeonju Go}
\affiliation{Physics Division, Brookhaven National Laboratory,
             Upton, New York 11973, USA}
\affiliation{Department of Physics and Astronomy, Stony Brook University,
             Stony Brook, New York 11794, USA}
\author{Yihui Ren}
\affiliation{Computing and Data Sciences Directorate, Brookhaven National
             Laboratory, Upton, New York 11973, USA}
\author{Jin Huang}
\affiliation{Physics Division, Brookhaven National Laboratory,
             Upton, New York 11973, USA}
\author{Maria Chamizo-Llatas}
\affiliation{Physics Division, Brookhaven National Laboratory,
             Upton, New York 11973, USA}

\date{\today}

\begin{abstract}
Simulations of the hydrodynamic evolution of the quark-gluon plasma (QGP) require solving computationally expensive partial differential equations. A single rapidity-dependent (3+1D) viscous event takes approximately ten CPU core-hours, and global analyses of heavy-ion data require of order $10^4$ events at each of hundreds of points in parameter space. Neural operators can learn such spatiotemporal dynamics, but neural-operator surrogates for the QGP have focused mainly on boost-invariant (2+1D) evolution. We build on TC-QGP, a time-conditioned neural operator that encodes the initial state once, decodes all proper-time frames in a single pass and tracks the moving edge of the fireball with a gated mask, and apply it to the full 3+1D viscous state, including the shear and bulk stresses, with centrality conditioning. Since purely data-driven training does not enforce the conservation laws governing the evolution, we further introduce a physics-informed loss that penalizes the energy-conservation residual in Milne coordinates. In 3D-Glauber+MUSIC simulations of Au+Au collisions at $\sqrt{s_{NN}} = 200$~GeV, the surrogate predicts a full event in about one second on a single GPU with a relative error of 7.7\% in the energy density, about half that of a Fourier neural operator baseline trained on the same data. On centralities held out from training, physics-informed training lowers the mean error in the energy density, temperature, pressure, and flow by 43\%. 
This is a much stronger effect than on centralities seen in training, demonstrating the importance of the physics-informed loss for the generalization of the model.
These results establish physics-informed neural operators as a route to replacing the 3+1D hydrodynamic stage in global analyses of heavy-ion data.
\end{abstract}

\maketitle

\section{Introduction}
\label{sec:intro}

The quark-gluon plasma (QGP) created in ultra-relativistic heavy-ion collisions at the Relativistic Heavy Ion Collider (RHIC) and the Large Hadron Collider (LHC) exists for a few $10^{-23}$~s and is never observed directly~\cite{gyulassy2004new}. Its properties, most prominently the specific shear and bulk viscosities $\eta/s$ and $\zeta/s$, are inferred by comparing final-state hadron spectra and correlations with a multistage model~\cite{Gale:2013da}: a pre-equilibrium initial state~\cite{Gelis:2016upa}, relativistic viscous hydrodynamics of the expanding plasma~\cite{Shen:2020mgh}, and a hadronic afterburner~\cite{Bass:1998ca,Bleicher:1999xi,SMASH:2016zqf}. Global Bayesian analyses~\cite{bernhard2019bayesian,JETSCAPE:2020mzn,nijs2021bayesian,Heffernan:2023utr} constrain more than ten transport and initial-state parameters at once, which requires running this model at hundreds of points in parameter space, each with of order $10^4$ events of fluctuating initial conditions. The hydrodynamic stage dominates the cost. A boost-invariant (2+1D) event takes of order ten core-minutes, while a rapidity-dependent (3+1D) event takes approximately ten core-hours on a CPU with the hydrodynamic simulation \MUSIC{}~\cite{schenke2011music,paquet2016production}. A full 3+1D analysis therefore requires of order $10^7$ to $10^8$ core-hours. 
Most global analyses consequently rely on boost-invariant simulations. At RHIC energies, however, boost invariance is broken, and rapidity-dependent observables carry information on the initial state and transport properties that 2+1D simulations cannot access~\cite{Shen:2017bsr,Shen:2022oyg}. Full 3+1D Bayesian analyses have been carried out only recently~\cite{Shen:2023awv,Jahan:2024bayes3D,Mankolli:2026jetscape3D}, and their cost is dominated by the hydrodynamic stage. 

Existing global analyses also rely on emulators that predict the bulk observables resulting from the hydrodynamic simulation rather than the entire evolution history.
Hard probes, including jets, heavy quarks and electromagnetic radiation, are produced in or traverse the medium, and their modification is computed on the full space-time history of the temperature and flow fields~\cite{paquet2016production,Ke:2018lido,Cao:2021jetscapeqhat}. Bayesian analyses of the jet transport coefficient $\hat{q}$, for example, embed jet evolution in event-by-event hydrodynamic backgrounds~\cite{Cao:2021jetscapeqhat,Ehlers:2024jetscape}. A surrogate that predicts the hydrodynamic fields can feed every downstream calculation, whereas an emulator of observables serves only the observables it was trained on.

Machine learning has entered heavy-ion modeling at both levels. Deep learning has identified the equation of state used in hydrodynamic simulations from final-state spectra~\cite{Pang:2016vdc}, and Gaussian-process emulators of bulk observables are now standard in global Bayesian analyses~\cite{bernhard2019bayesian,JETSCAPE:2020mzn,nijs2021bayesian,Heffernan:2023utr,Roch:2024xhh}. Transfer learning reduces the number of simulations needed across collision systems~\cite{Liyanage:2022byj}, convolutional networks predict event-by-event flow coefficients and multiplicities from initial densities~\cite{Hirvonen:2023lqy}, a conditional diffusion model maps initial profiles to final spectra~\cite{Sun:2024lgo}, and neural-network predictions have been incorporated into a Bayesian analysis of QCD matter~\cite{Auvinen:2026haf}. Surrogates of the evolution itself are more recent. A stacked U-Net predicted the final medium profiles of 2+1D events~\cite{huang2021deep}. The first application of Fourier neural operators (FNOs)~\cite{li2021fourier,kovachki2023neural} to QGP hydrodynamics emulated 2+1D evolution with percent-level accuracy in the hot interior of the fireball and was validated on hadronic flow and jet-quenching observables~\cite{Stewart:2025vua}, and a recurrent FNO extended 2+1D ideal hydrodynamics in time and across lattice resolutions~\cite{Bao:2026rfno}. All of these surrogates assume boost invariance and learn from solver output alone. To our knowledge, no surrogate in the published literature predicts the full 3+1D viscous evolution.

Extending neural operators to 3+1D QGP hydrodynamics is not a matter of scale alone. The fireball expands rapidly, especially along the beam axis, so the energy density falls by more than two orders of magnitude over the evolution, and the operator must reproduce fields whose scale changes continuously with proper time. The medium has a moving edge where the fields fall steeply to vacuum, and spectral architectures, biased toward smooth and globally supported functions, produce ringing there that leaks into the vacuum. A full event spans some sixty proper-time frames of ten coupled fields on a grid of order $10^6$ cells, so memory, rather than parameter count, limits what can be trained on a single accelerator, and autoregressive emulators accumulate error over the long rollout.

A second issue is specific to physics. A surrogate trained only to reproduce the solver output field by field is not constrained by the conservation laws that govern the evolution. Physics-informed neural networks embed the residual of the governing equations in the loss~\cite{raissi2019physics}, physics-informed neural operators extend this to operator learning~\cite{Li:2024pino}, and related methods enforce conservation laws directly~\cite{Hansen:2023probconserv}. In heavy-ion physics, physics-informed networks have been applied to Bemfica--Disconzi--Noronha--Kovtun (BDNK) diffusion~\cite{ChomaliCastro:2026bdnk}, to heavy-quark diffusion in an expanding medium~\cite{Fan:2026hqpinn}, and to angular-momentum conservation in relativistic spin hydrodynamics~\cite{Matsuda:2025spinpinn}. For the QGP, the governing equations are the local conservation of energy and momentum, $D_\mu T^{\mu\nu}=0$, closed by an equation of state and relaxation equations for the viscous stresses~\cite{Muller1967,Israel1976,IsraelStewart1979,Romatschke2010,Rocha2024}, and in Milne coordinates energy conservation contains a geometric work term from the longitudinal expansion. The open question is what the constraint buys beyond accuracy on the training distribution. A surrogate for Bayesian inference must interpolate in its conditioning variables, the transport coefficients among them. Including a physics-informed loss is expected to improve the generalization of the model to unseen parameters or event selections. Centrality provides a first, physically controlled test of improved generalization of models with physics-informed loss terms: it changes the size, average temperature and lifetime of the fireball, and held-out classes probe interpolation.

This paper addresses both questions. First, it extends TC-QGP~\cite{lee2026efficient}, a time-conditioned neural operator designed for the expanding, dissipative fireball and previously tested on 2+1D events and on the six ideal fields (energy density, temperature, pressure and flow velocity) of 3+1D events in the most central (0--5\%) class, to the full 3+1D viscous state, including the shear and bulk stresses, and conditions it on centrality, so that a single model covers 0--60\% (Sec.~\ref{sec:models}). A full-rank FNO trained under identical conditions serves as the baseline. Second, it introduces a physics-informed loss built on the energy-conservation residual in Milne coordinates (Sec.~\ref{sec:physics}). Third, it evaluates both surrogates on 3D-Glauber+\MUSIC{} Au+Au events at $\sqrt{s_{NN}} = 200$~GeV in seven centrality classes, three of which are held out from training (Secs.~\ref{sec:experiments} and~\ref{sec:results}). TC-QGP predicts a full event in about one second on a single GPU, with 6.5 times fewer parameters than the FNO and a lower error in every ideal field and in the viscous fields on average. With data-only training, the error of both architectures on held-out classes is about 50\% larger than on seen classes. Physics-informed training reduces this excess to 3\% for the FNO and 6\% for TC-QGP, nearly closing the error gap between seen and held-out classes for both architectures.

\begin{figure*}[t]
\centering
\includegraphics[width=\textwidth,trim=15 12 10 10,clip]{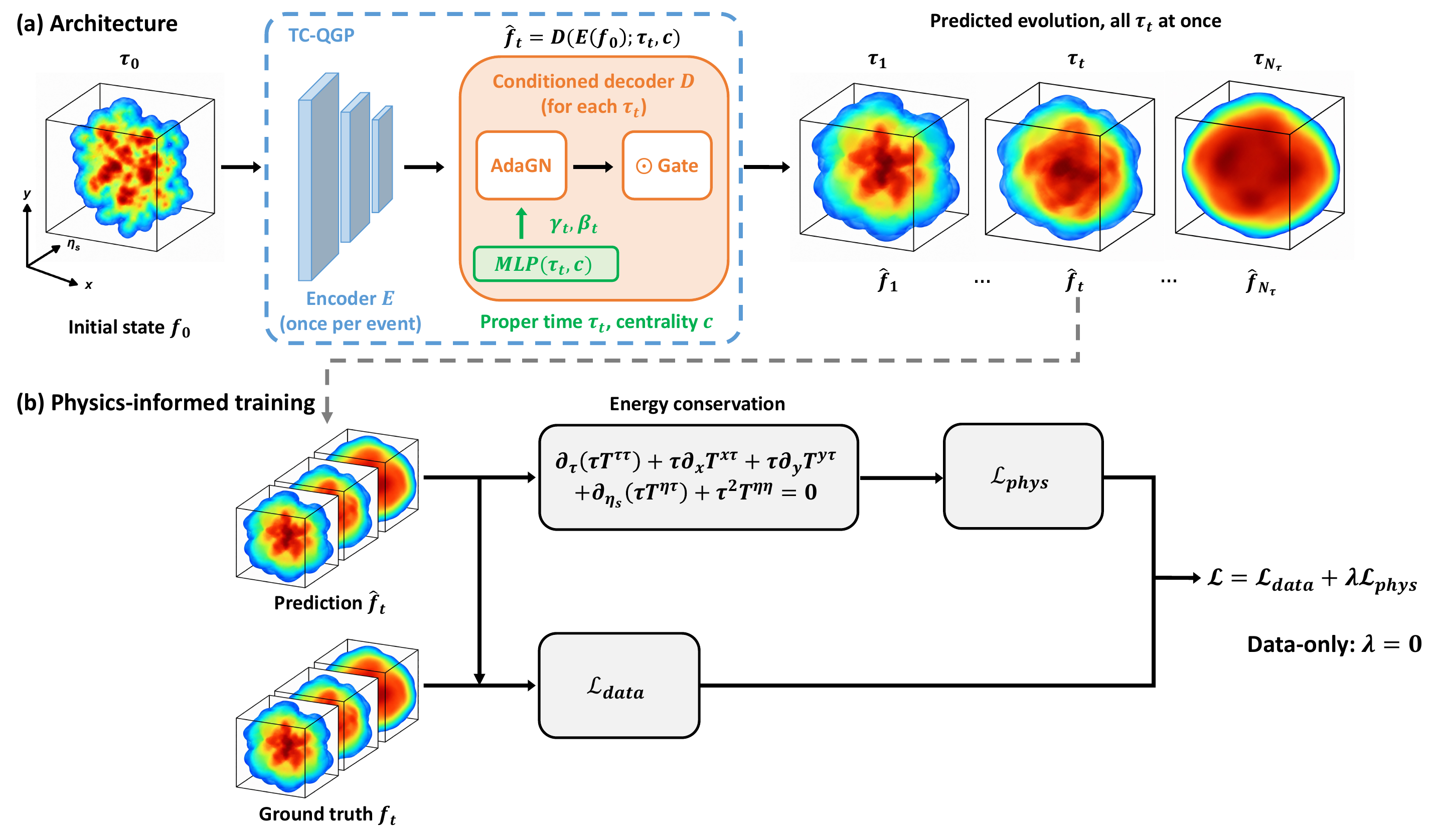}
\caption{\label{fig:overview}
Overview. (a) Architecture. The initial state at $\tau_0$ is encoded once,
and each proper-time frame is decoded by a decoder conditioned on $\tau$ and
on centrality $c$, with a gated mask for the fireball support. Each frame
$f_t$ holds the ten predicted fields: the energy density $\epsilon$, three flow
components, five shear-stress components and the bulk pressure
(Sec.~\ref{sec:simdata}). (b)
Physics-informed training. The residual of energy conservation in Milne
coordinates is computed on the predicted frames and added to the data loss
with a weight $\lambda$ that balances the data and physics terms. For
$\lambda=0$ the objective reduces to data-only training.}
\end{figure*}
\vspace{-2mm}
\section{Problem setup}
\label{sec:data}

\subsection{Hydrodynamic model}
\label{sec:hydro}

The QGP is described by second-order relativistic viscous hydrodynamics.
Its evolution follows from the local conservation of energy and momentum,
\begin{equation}
  D_\mu T^{\mu\nu} = 0, \quad
  T^{\mu\nu} = (\epsilon + P + \Pi)\,u^\mu u^\nu - (P + \Pi)\,g^{\mu\nu}
               + \pi^{\mu\nu},
  \label{eq:conservation}
\end{equation}
with covariant derivative $D_\mu$, energy-momentum tensor $T^{\mu\nu}$,
energy density $\epsilon$, pressure $P$, flow four-velocity $u^\mu$,
bulk viscous pressure $\Pi$ and shear-stress tensor $\pi^{\mu\nu}$, closed by
an equation of state $P(\epsilon)$ and by Israel--Stewart-type relaxation
equations for $\pi^{\mu\nu}$ and $\Pi$~\cite{schenke2011music,Denicol:2012cn}. The
transport coefficients depend on temperature. The specific shear viscosity
has a minimum $\eta/s=0.11$ at $T=206$~MeV with slopes of
$\mp2.0$~GeV$^{-1}$ below and above it, and the specific bulk viscosity
peaks at $\zeta/s=0.093$ at $T=181$~MeV with width $68$~MeV and skewness
$-0.8$~\cite{Mankolli:2026jetscape3D}. The
net-baryon density is set to zero. Heavy-ion
simulations use Milne coordinates $(\tau, x, y, \eta_s)$ with longitudinal
proper time $\tau=\sqrt{t^2-z^2}$ and spacetime rapidity
$\eta_s=\tfrac12\ln[(t+z)/(t-z)]$, in which the nearly boost-invariant
longitudinal expansion at RHIC energies is smooth and the metric is
$g_{\mu\nu}=\mathrm{diag}(1,-1,-1,-\tau^2)$.

\subsection{State representation}
\label{sec:simdata}

Events are generated for Au+Au collisions at $\sqrt{s_{NN}}=200$~GeV with
the 3D-Glauber initial state~\cite{Shen:2017bsr,Shen:2022oyg},
evolved by the 3+1D viscous hydrodynamic solver
\MUSIC{}~\cite{schenke2011music,schenke2011flow,paquet2016production}. The state of an event is
represented on the grid of the solver. Each event is stored as an array of $C=10$ fields on an $N_{\eta_s}\times N_x\times N_y$ spatial grid in $(\eta_s, x, y)$ at $N_\tau$ proper times, with $N_{\eta_s}=72$ and
$N_x=N_y=128$, cell sizes $\Delta x=\Delta y=0.236$~fm and
$\Delta\eta_s=0.197$, covering $x,y\in[-15.0,15.0]$~fm and
$\eta_s\in[-7.0,7.0]$. The frames are $\tau_t=\tau_0+t\,\Delta\tau$,
$t=0,\dots,N_\tau$, with $N_\tau=60$, $\Delta\tau=0.2$~fm/$c$ and
$\tau_0=0.4$~fm/$c$, i.e.\ from the start of hydrodynamics to
$12.4$~fm/$c$. The solver ends an event once every cell has dropped
below the particlization energy density $\epsilon_{\rm sw}=0.12$~GeV/fm$^3$
($T\simeq137$~MeV). Events that end earlier are padded with empty frames that
are excluded from every loss and metric, and for this study events that run longer are truncated at $12.4$~fm/$c$. This setup defines the training data, not the method: neither surrogate uses any property of the collision system, the beam energy or the 3D-Glauber model beyond the stored fields and the centrality class, and the same procedure applies to events from other initial-state models.

The ten fields are the energy density $\epsilon$, the spatial flow
components $u^x$, $u^y$ and $\tau u^{\eta}$, the five independent
shear-stress components in the \MUSIC{} output convention
$W^{\mu\nu}=\pi^{\mu\nu}/(\epsilon+P)$ for $\mu\nu=xx,xy,x\eta,yy,y\eta$ (with the same $\tau$ rescaling for the $\eta$ index), and the bulk pressure in the same convention, $\Pi/(\epsilon+P)$. The temporal component $u^\tau$
follows from normalization $u^\mu u_\mu=1$ and the remaining shear
components from tracelessness and transversality. These ten quantities are
what the surrogates predict, while the pressure and temperature are not predicted.
They are obtained from the predicted energy density
through the HotQCD lattice-QCD equation of state~\cite{bazavov2014equation} used by \MUSIC{}, tabulated as $P(\epsilon)$ and $T(\epsilon)$.
We refer to $\epsilon$, $T$, $P$ and the three flow components as the
ideal fields, and to the five shear components and the bulk pressure as the
viscous fields.

\subsection{Learning problem}
\label{sec:operator}

Let $f_t\in\mathbb{R}^{C\times N_{\eta_s}\times N_x\times N_y}$ be the
stored fields at $\tau_t$, with $f_0$ the initial state. The surrogates
(Sec.~\ref{sec:models}) learn an operator
\begin{equation}
  \mathcal{G}_\theta : (f_0, c) \longmapsto (f_1,\dots,f_{N_\tau}),
\end{equation}
where $c$ denotes the centrality class, producing all $N_\tau$ output frames in a
single forward pass with no autoregressive stepping. This formulation is
possible because, unlike a forecasting problem with an open-ended horizon,
the hydrodynamic stage has a finite one set by the physics. The evolution
ends once every cell has cooled below the particlization energy density
(Sec.~\ref{sec:simdata}), so the set of frames to be predicted is bounded.
The choice is also deliberate because autoregressive emulators accumulate
error frame by frame, and the dissipative character of the flow means that
late-time fields are small targets on which accumulated errors are
relatively large. The proper time enters as a conditioning variable because
the scale of most fields changes continuously with $\tau$. All fields are normalized per channel
and per frame by root-mean-square scales $A_{k}(\tau_t)$ measured on the
training set (Sec.~\ref{sec:norm}).

\section{Neural operator surrogates}
\label{sec:models}

\subsection{Neural operators}
\label{sec:no}

A neural operator learns a map between fields, here from the initial state
to its hydrodynamic evolution, with layers that act on the field over the
whole domain~\cite{kovachki2023neural}. The Fourier neural operator
(FNO)~\cite{li2021fourier} builds this map from layers that combine a
pointwise linear map with a convolution evaluated in Fourier space. The
convolution kernel is learned on a truncated set of low Fourier modes along
each axis, so each layer captures the global structure of the field at once,
at a cost set by the number of retained modes. This design has made FNOs accurate and efficient surrogates for classical fluid flows and for weather~\cite{li2021fourier,pathak2022fourcastnet}, as well as 2+1D hydrodynamic evolution of heavy ion collisions \cite{Stewart:2025vua}. In the latter case, the number of modes becomes a trade-off between accuracy near the edge of the fireball and cost. The fireball is surrounded by vacuum, where every field vanishes, and near its low-density edge, which moves with $\tau$, the fields fall steeply toward zero. A small number of smooth Fourier modes represents such a steep drop poorly and produces ripples near the edge that spill into the vacuum, as in the Gibbs phenomenon~\cite{gottlieb1997gibbs}. An FNO with few modes therefore smears the
edge and leaves artifacts in the periphery~\cite{wang2026lgno}. Retaining more modes is
costly in 3D, because the number of learned weights in each layer grows
with the product of the mode counts along the three axes.

\subsection{TC-QGP: encode once, decode in proper time}
\label{sec:tcqgp}

TC-QGP separates the problem into a spatial encoding of the initial state,
computed once per event, and a decoding step repeated for every proper time,
\begin{equation}
  \hat f_t = \mathcal{D}\big(\mathcal{E}(f_0);\,\tau_t,\,c\big),
  \qquad t=1,\dots,N_\tau,
  \label{eq:tcqgp}
\end{equation}
where $\mathcal{E}$ is the encoder and $\mathcal{D}$ the decoder, conditioned
on the proper time $\tau_t$ and the centrality $c$. The decoder modulates the
encoded state with $\tau_t$ and $c$ through adaptive
normalization~\cite{perez2018film,dhariwal2021diffusion} and
passes it through a gated spatial mask. Together with the encoder, these
three components address the difficulties named in the introduction. TC-QGP was introduced in
Ref.~\cite{lee2026efficient} for 2+1D events and for 3+1D events of the 0--5\%
class with six fields on a smaller grid. Here we apply it to the ten-field state of
Sec.~\ref{sec:simdata} and extend the decoder, which in that work was
conditioned on $\tau_t$ alone, to the centrality $c$ as well
(Fig.~\ref{fig:overview}a).

\paragraph{Factorized spectral encoder.}
The encoder $\mathcal{E}$ is a stack of Tucker-factorized spectral
layers~\cite{kossaifi2023multi} of width $d_h=64$ with $(14,54,54)$
retained modes along $(\eta_s,x,y)$. In each layer the spectral weight tensor
is approximated by a low-rank Tucker decomposition~\cite{tucker1966some},
whose size relative to the full tensor is set by a rank fraction $r=0.15$. This
reduces the memory taken by the spectral weights, their gradients and their
optimizer state. The encoder output, a latent state $h=\mathcal{E}(f_0)$,
is computed once per event and shared by all output frames, so the initial
state is encoded only once however many frames are decoded.

\paragraph{Conditioned decoder.}
A small multilayer perceptron (MLP) maps the proper time $\tau_t$ and the
centrality $c$ to a conditioning code, which modulates the shared latent
through adaptive group normalization (AdaGN)~\cite{dhariwal2021diffusion}.
The code rescales and shifts each latent channel, so every frame is decoded
from the same latent features, adjusted for its own proper time. This gives the decoder an explicit,
smooth handle on the proper time and suits a dissipative evolution, in which
the scale of every field changes continuously with $\tau$. The centrality enters as a scalar, the midpoint of its class (e.g.\ $0.025$ for 0--5\%). A centrality class held out from training is then an intermediate value of a variable the network has seen at neighboring values, and seen and held-out classes are treated identically.
Before the AdaGN, the latent is rescaled per event to unit root-mean-square.
Group normalization is invariant to this rescaling, which only keeps the
group statistics within floating-point range.

\paragraph{Gated spatial mask.}
As discussed in Sec.~\ref{sec:no}, spectral layers leave artifacts in the vacuum around the fireball. Because the support of the medium moves with $\tau$, TC-QGP multiplies the modulated features by a learned gate with values between 0 and 1, computed from the same features~\cite{lee2026efficient}, so the gate changes from frame to frame. The gate has no supervision of its own and is learned jointly with the fields. It is designed to act as a soft mask on the fireball support and to suppress spurious values in the vacuum. A co-trained spatial mask has likewise been used to handle the zero boundary in the compression of sparse detector data~\cite{Huang:2021bcae}.

\subsection{Fourier neural operator baseline}
\label{sec:fno}

The baseline is a 3D FNO with four Fourier layers of width 64, the same $(14,54,54)$ retained modes as the TC-QGP encoder, and Gaussian error linear unit (GELU)
nonlinearities~\cite{hendrycks2016gaussian}. For a 2+1D flow, Ref.~\cite{li2021fourier}
treats time as a third Fourier dimension and predicts the full trajectory in one evaluation. In 3+1D this becomes a four-dimensional operator that holds the latent fields of all frames in memory at once, which is prohibitive at this resolution. The target proper time
and the centrality are therefore concatenated to the input as two constant channels, so each
output frame is produced independently from $(f_0,\tau_t,c)$, and the
frames are evaluated in batches. With this choice the baseline
solves the same single-pass problem as TC-QGP (Sec.~\ref{sec:operator}), and
the two models differ in architecture alone. The FNO re-encodes the initial
state for every frame, running all of its spectral layers $N_\tau$ times per
event, and sees $\tau_t$ and $c$ only at its input. TC-QGP runs its spectral layers
once per event, modulates its features with $\tau_t$ and $c$ in the decoder and gates
the support. 

\section{Physics-informed training}
\label{sec:physics}

\subsection{Energy conservation in Milne coordinates}
\label{sec:energyeq}

In Milne coordinates the
covariant derivative carries geometric source terms, and the
$\nu=\tau$ component of Eq.~\eqref{eq:conservation}, energy conservation,
reads
\begin{equation}
\begin{split}
  \partial_\tau(\tau T^{\tau\tau})
  + \tau\,\partial_x T^{x\tau} + \tau\,\partial_y T^{y\tau}& \\
  + \partial_{\eta_s} (\tau T^{\eta\tau}) + \tau^2 T^{\eta\eta} &= 0 .
\end{split}
  \label{eq:energy}
\end{equation}
The combinations $\tau T^{\eta\tau}$ and $\tau^2 T^{\eta\eta}$ have the units
of energy density, like $T^{\tau\tau}$, $T^{x\tau}$ and $T^{y\tau}$, and are
assembled directly from the stored fields, whose $\eta$ components are
already rescaled by $\tau$ (Sec.~\ref{sec:simdata}).
The last term is the work done by the longitudinal expansion. Omitting it
would turn the ideal Bjorken flow~\cite{bjorken1983} itself into an apparent
violation. Equation~\eqref{eq:energy}
is the quantity the physics-informed objective of this section constrains.

\subsection{Data term}
\label{sec:dataloss}

The data term is the relative $L_2$ error of each field at each frame,
averaged over fields and frames,
\begin{equation}
  \mathcal{L}_{\rm data}
  = \frac{1}{N_\tau}\sum_{t=1}^{N_\tau}\frac{1}{C}\sum_{k=1}^{C}
    \frac{\| \hat f^{\,k}_t - f^{k}_t\|_2}
         {\| f^{k}_t\|_2} .
  \label{eq:dataloss}
\end{equation}
Relative errors equalize the influence of fields whose magnitudes differ by
orders of magnitude (the viscous stresses are small compared with
$\epsilon$) and of frames at early and late proper times.

\subsection{Conservation term}
\label{sec:residual}

The data term does not test whether a prediction conserves energy. For this
we evaluate the residual of Eq.~\eqref{eq:energy} on the predicted fields in
physical units. $T^{\mu\nu}$ is assembled from the ten fields as in
Eq.~\eqref{eq:conservation}, with $u^\tau$ from normalization, the remaining
shear components from tracelessness and transversality, and $P(\epsilon)$
from the lattice-QCD equation of state (Sec.~\ref{sec:simdata}). With
centered differences, the residual at frame $t$ is
\begin{equation}
\begin{split}
  \mathcal{R}_t ={}& \delta_\tau(\tauT)_t
  + \tau_t\,\delta_x T^{x\tau}_t + \tau_t\,\delta_y T^{y\tau}_t \\
  &+ \delta_{\eta_s}(\tau T^{\eta\tau})_t + (\tau^2 T^{\eta\eta})_t ,
\end{split}
  \label{eq:residual}
\end{equation}
where $\delta_a g=[g(a+\Delta a)-g(a-\Delta a)]/(2\Delta a)$  along direction 
$a\in\{\tau,\eta_s,x,y\}$. $\mathcal{R}_t$ is a field on the grid, evaluated
at every interior cell and every frame, with $t=0$ given by $f_0$.
Its size relative to the ground truth is
$\Rloc_t=\|\mathcal{R}_t\|_2/\|(\tauT)_t\|_2$, with both norms over the hot core of the fireball, away from the edge where the stencil reaches into the vacuum. The division removes the decay of the energy density with $\tau$.
Even for the solver output $\Rloc_t$ is not exactly zero, because the centered differences on the stored grid and frames only approximate the derivatives, and \MUSIC{} uses a different scheme and a finer time step. Pushing the prediction below this level would work against the data term. We therefore take the median of $\Rloc_t$ over the training events of each centrality class $c$, frame by frame, as the solver floor $\Rloc^{\rm floor}_c(\tau_t)$,
and penalize only the excess over it,
\begin{equation}
  \mathcal{L}_{\rm phys}
  = \frac{1}{W}\sum_{t=1}^{N_\tau-1} w(\tau_t)\,
    \big[\max\!\big(0,\;\Rloc_t - \Rloc^{\rm floor}_{c}(\tau_t)\big)\big]^2 ,
  \label{eq:physloss}
\end{equation}
where the weight $w(\tau)$ restricts the term to a window of proper time
(Sec.~\ref{sec:training}) and $W=\sum_{t=1}^{N_\tau-1} w(\tau_t)$.
\label{sec:paired}

The two terms are combined as
\begin{equation}
  \mathcal{L} = \mathcal{L}_{\rm data} + \lambda\,\mathcal{L}_{\rm phys}.
  \label{eq:total}
\end{equation}
For each architecture we compare data-only training, which uses the data
term alone ($\lambda=0$), with physics-informed training, which includes the
conservation term (Fig.~\ref{fig:overview}b). In physics-informed training
$\lambda$ is zero in the early epochs and is switched on afterwards. Early in
training the predicted fields are still far from the solution, and the
residual then reflects these large errors rather than the violations of
conservation that this term is meant to correct. With $\lambda>0$ from
the start, the conservation term dominates the gradient and training becomes
unstable. The two trainings
share the same initialization, data order and hyperparameters, so differences
between them can be attributed to the conservation term.

\section{Training and evaluation}
\label{sec:experiments}

\subsection{Data splits and normalization}
\label{sec:splits}
\label{sec:norm}

Centrality classes are percentiles of the inelastic cross section,
assigned here by impact parameter. More central
collisions produce larger and hotter fireballs that live longer. We use seven classes, 0--5\%, 5--10\%, 10--20\%, 20--30\%,
30--40\%, 40--50\% and 50--60\%, with approximately 150 events in each of the two
most central classes and approximately 300 in each of the other five. Within each
class, 90\% of the events are used for training and 10\% for validation.
Models are trained on the training events of four classes, 0--5\%,
10--20\%, 30--40\% and 50--60\%, which we call seen. The other three,
5--10\%, 20--30\% and 40--50\%, are held out. Each of them lies between two seen classes, and none of its events is used in training. All errors are reported on the validation events, of the seen and of the held-out classes.
Each architecture is trained once with data-only and once with
physics-informed training (Sec.~\ref{sec:paired}), which gives four models.
For each field $k$ and frame $t$ we compute the root-mean-square
$A_k(\tau_t)$ over the fireball support of all training events, pooled over
centrality classes, and train on $f^k_t/A_k(\tau_t)$. The scale of
$\epsilon$ falls by a factor of about $2\times10^{2}$ between $\tau_0$
and the last frame, and at fixed $\tau$ the scales of different fields differ
by up to about $2\times10^{3}$.

\subsection{Training procedure}
\label{sec:training}

All models are trained with AdamW~\cite{loshchilov2019decoupled} for 200
epochs, with a learning rate of $10^{-4}$, a cosine learning-rate schedule,
weight decay $10^{-4}$, one event per batch and gradient-norm clipping at
$0.2$. Training uses bfloat16 mixed precision, with the spectral layers in
single precision, on NVIDIA A100 GPUs. Each model is trained with a single random seed.
In physics-informed training, $\lambda$ is zero for the first 20 epochs and
then rises linearly to $\lambda_{\max}=0.1$ over the next 20 epochs. The
conservation term is applied only in a training window of proper time. The weight $w(\tau)$ in Eq.~(7) rises linearly from zero to one between
3 and 4~fm/$c$, remains one from 4 to 9.5~fm/$c$, and falls linearly
to zero at 10.5~fm/$c$, with zero weight outside this interval. The solver floor is high at early proper times, and preliminary runs that included later frames showed unstable training. The floor is computed once before training. To bound the memory cost, the weighted average is estimated at every step from eight frames drawn at random from the window. For every run the reported checkpoint is the one with the lowest validation data loss, computed on the validation events of the seen classes. The held-out classes are used only for the final evaluation.

\subsection{Evaluation}
\label{sec:eval}

\begin{figure*}[t]
  \centering
  \begin{tabular}{@{}c@{\hspace{1mm}}c@{\hspace{3mm}}c@{}}
    & \textbf{Centrality 0--5\% (seen)} & \textbf{Centrality 5--10\% (held-out)} \\[1mm]
    \rotatebox{90}{\makebox[0.3058\textwidth]{\textbf{Energy density $\epsilon$}}} &
    \includegraphics[width=0.47\textwidth]{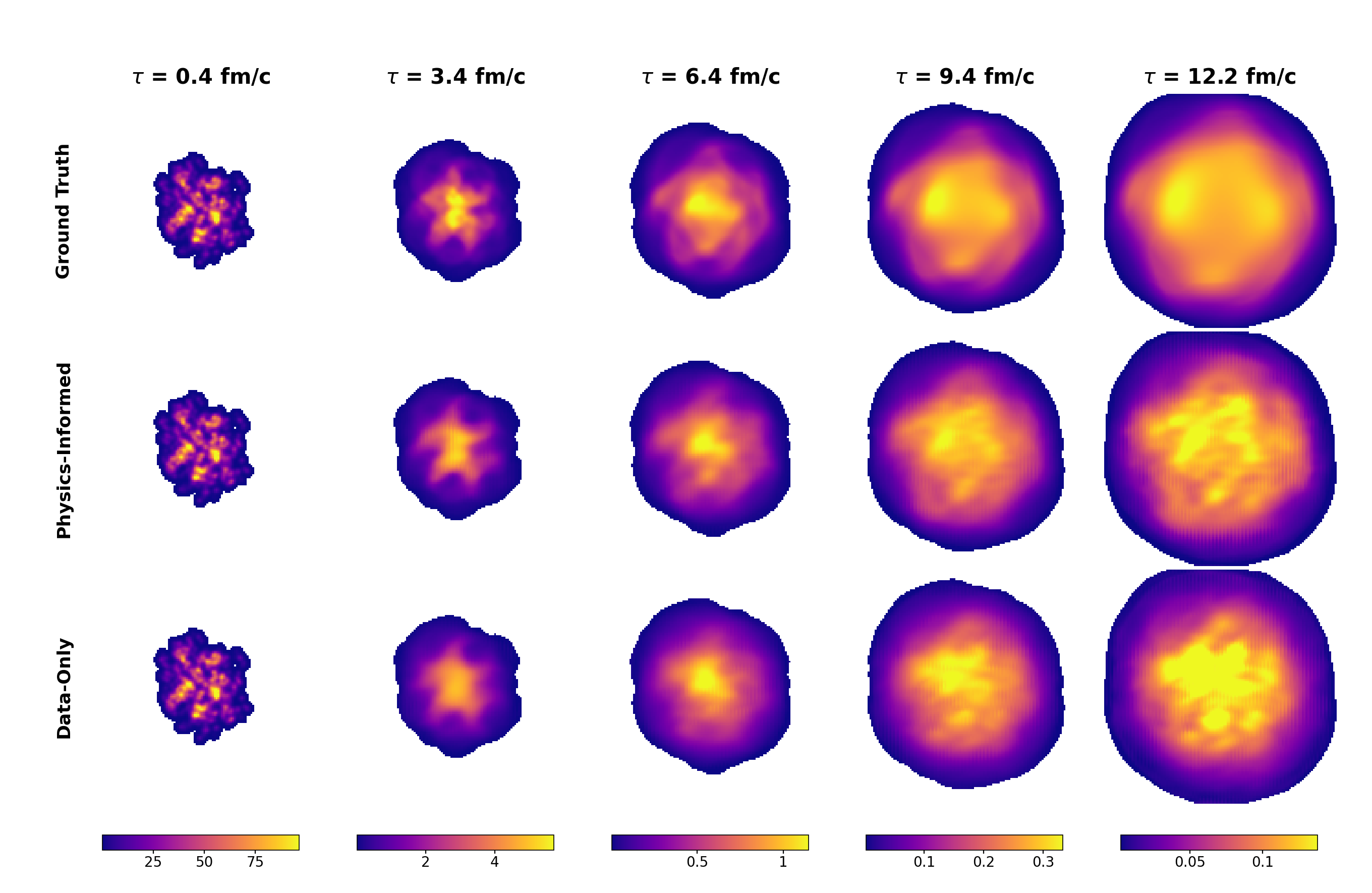} &
    \includegraphics[width=0.47\textwidth]{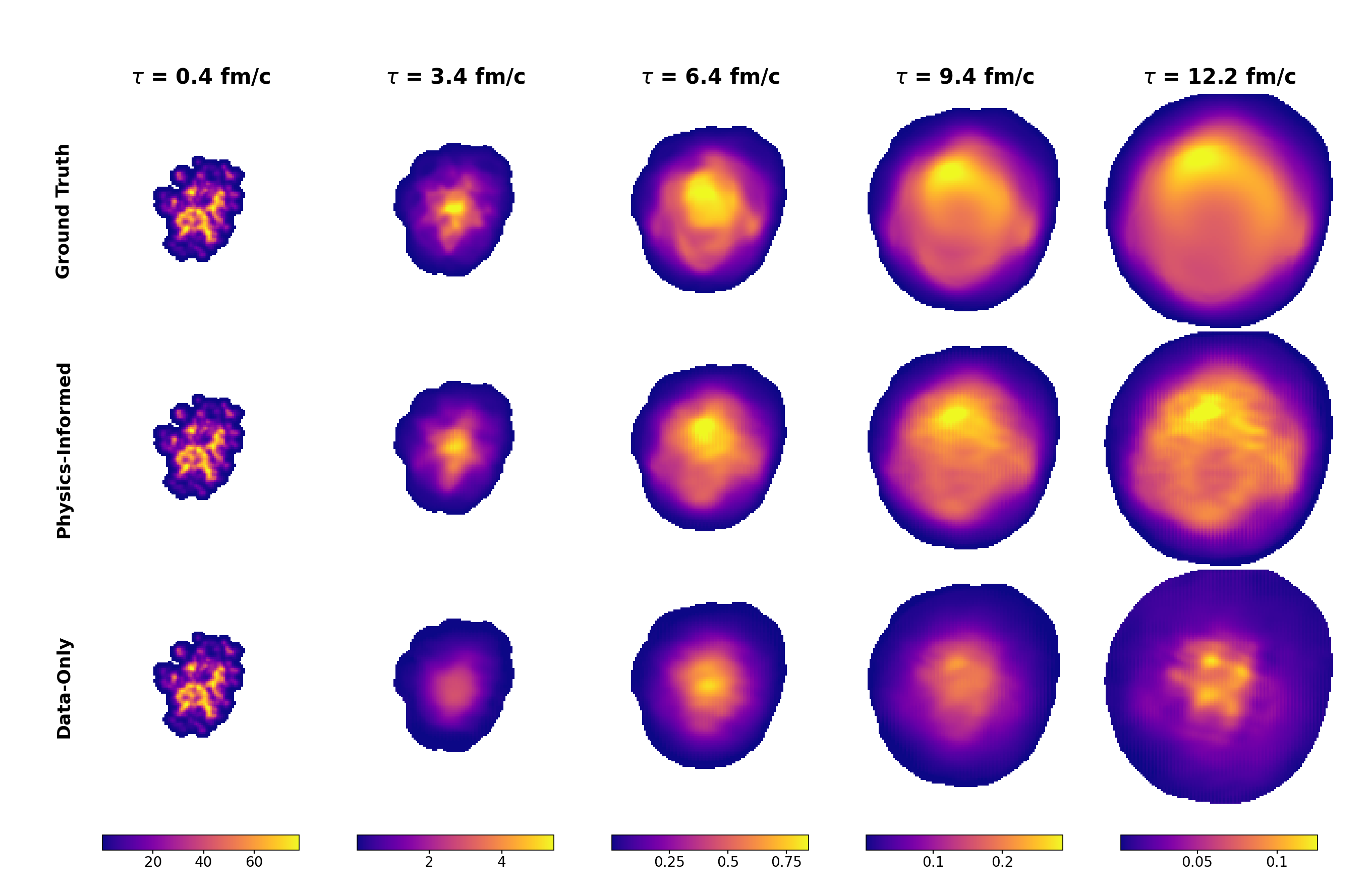} \\
    \rotatebox{90}{\makebox[0.3058\textwidth]{\textbf{Temperature $T$}}} &
    \includegraphics[width=0.47\textwidth]{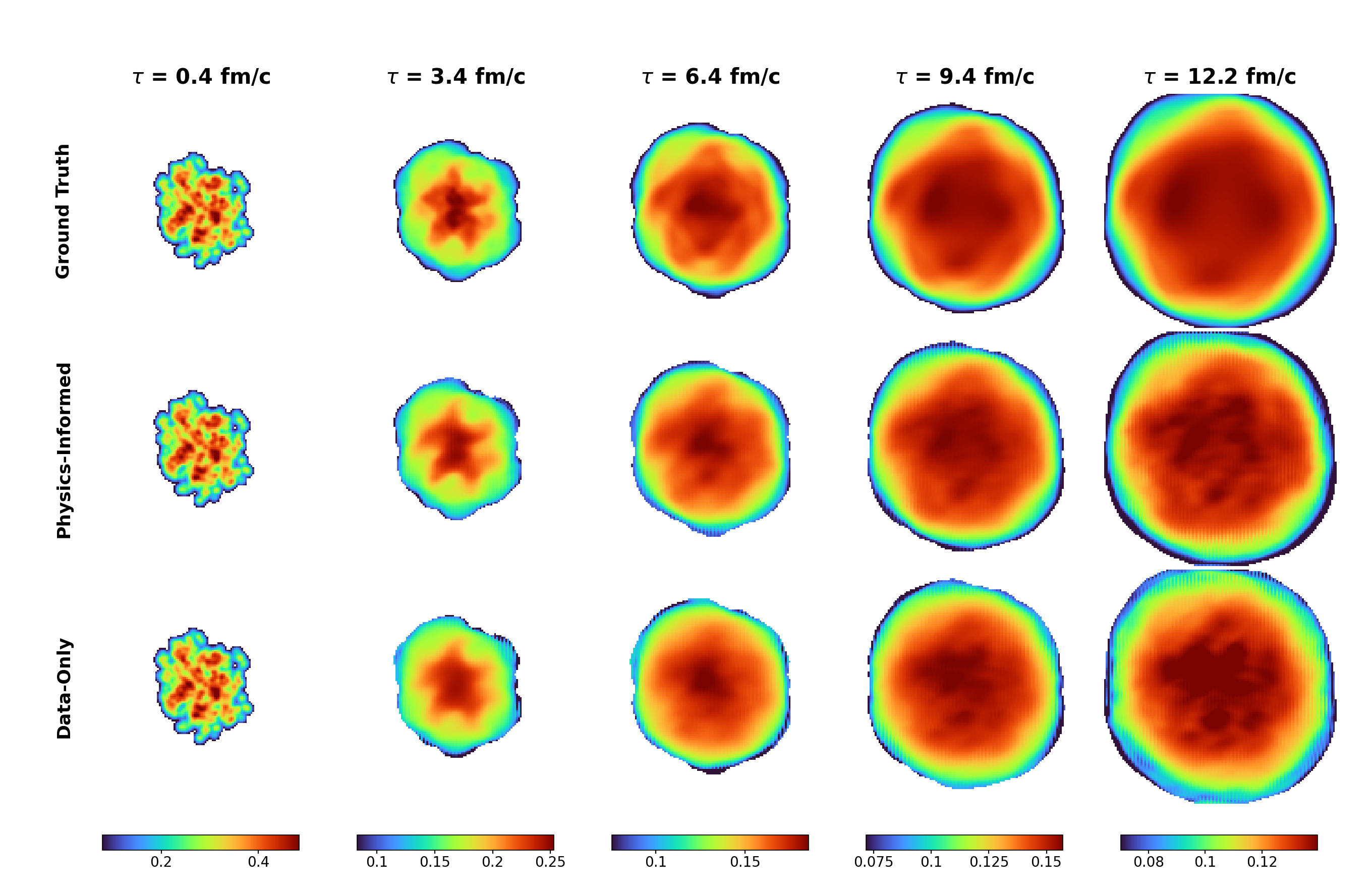} &
    \includegraphics[width=0.47\textwidth]{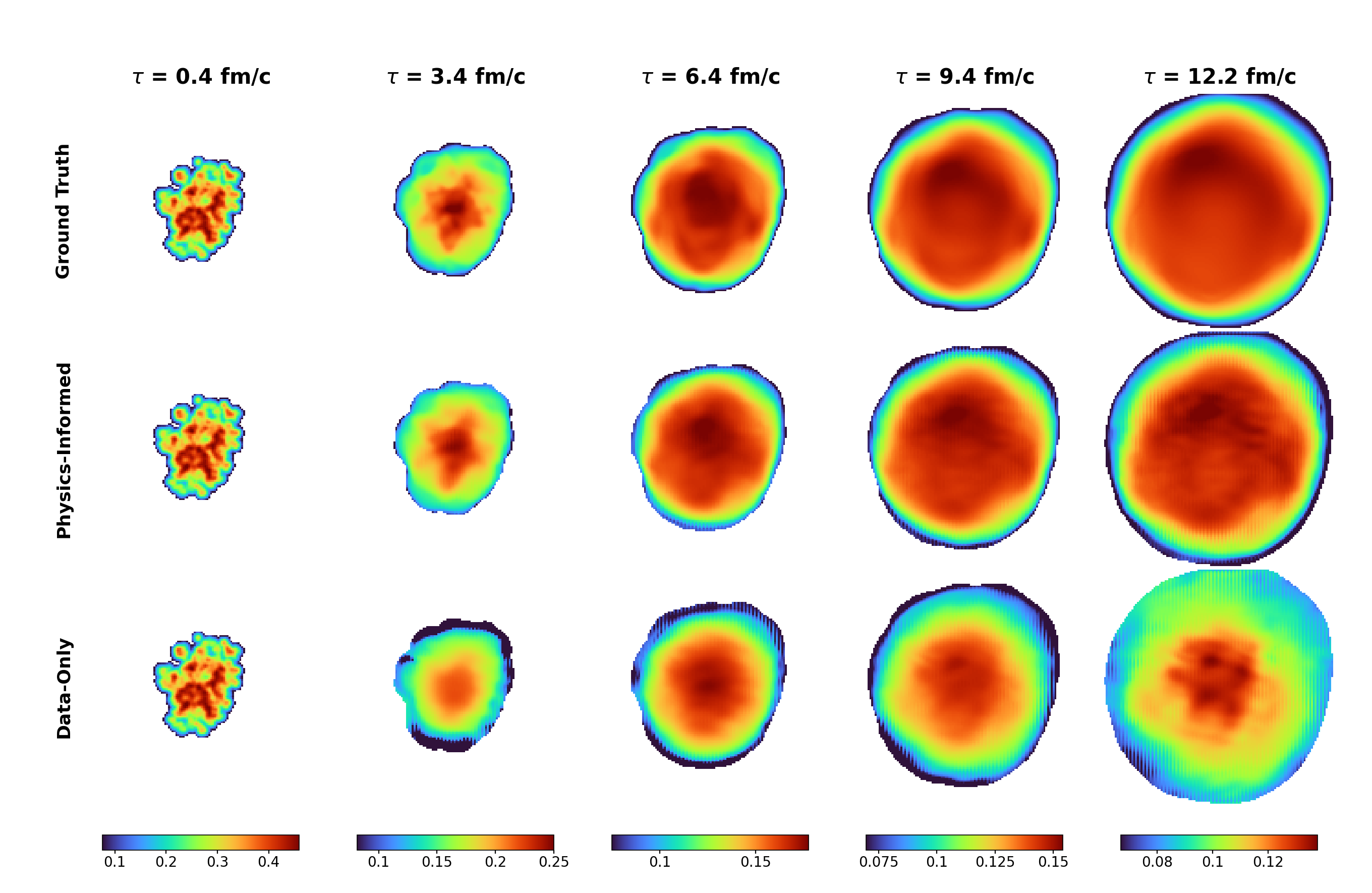} \\
    \rotatebox{90}{\makebox[0.3058\textwidth]{\textbf{Transverse flow $u^x$}}} &
    \includegraphics[width=0.47\textwidth]{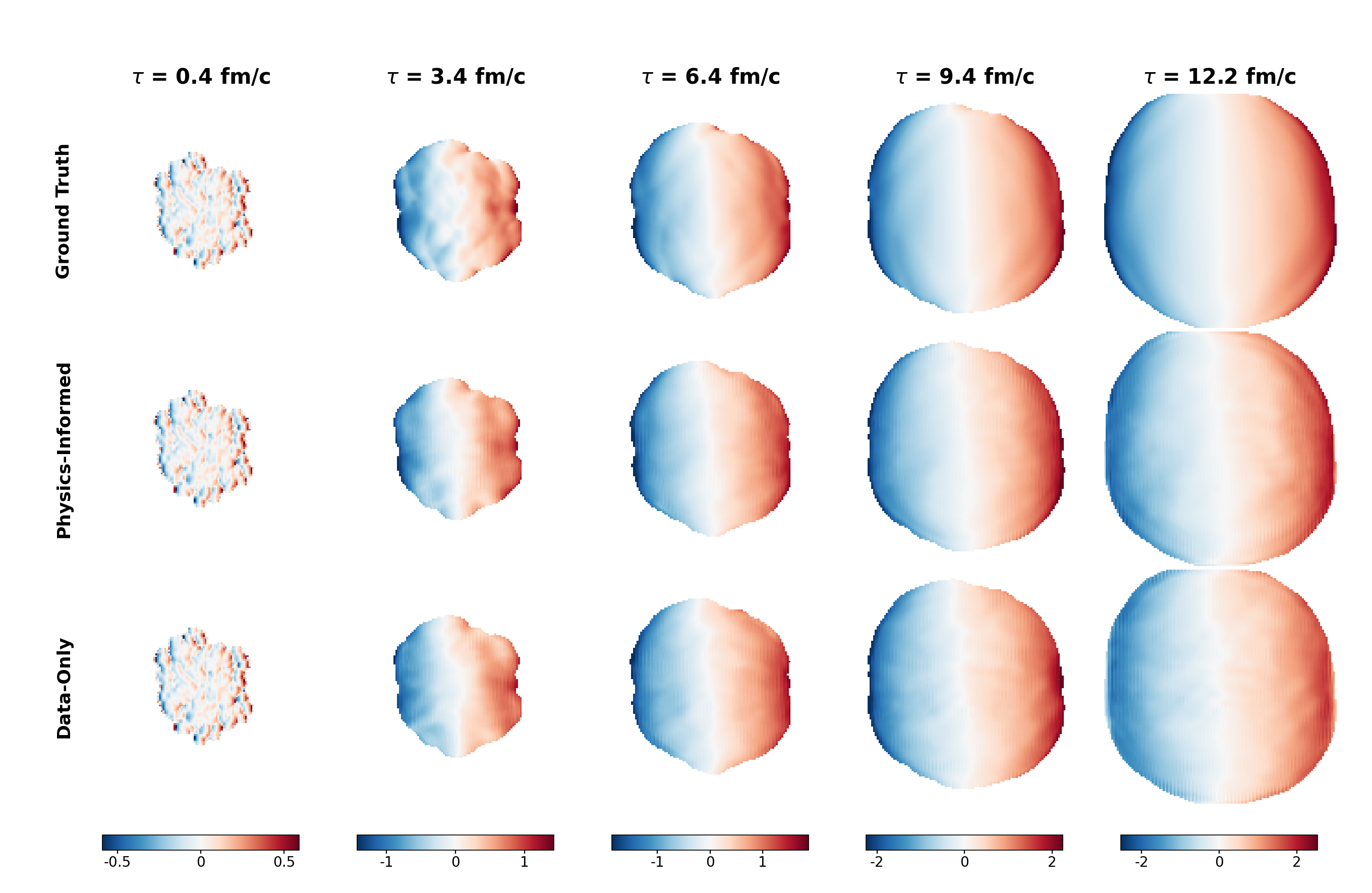} &
    \includegraphics[width=0.47\textwidth]{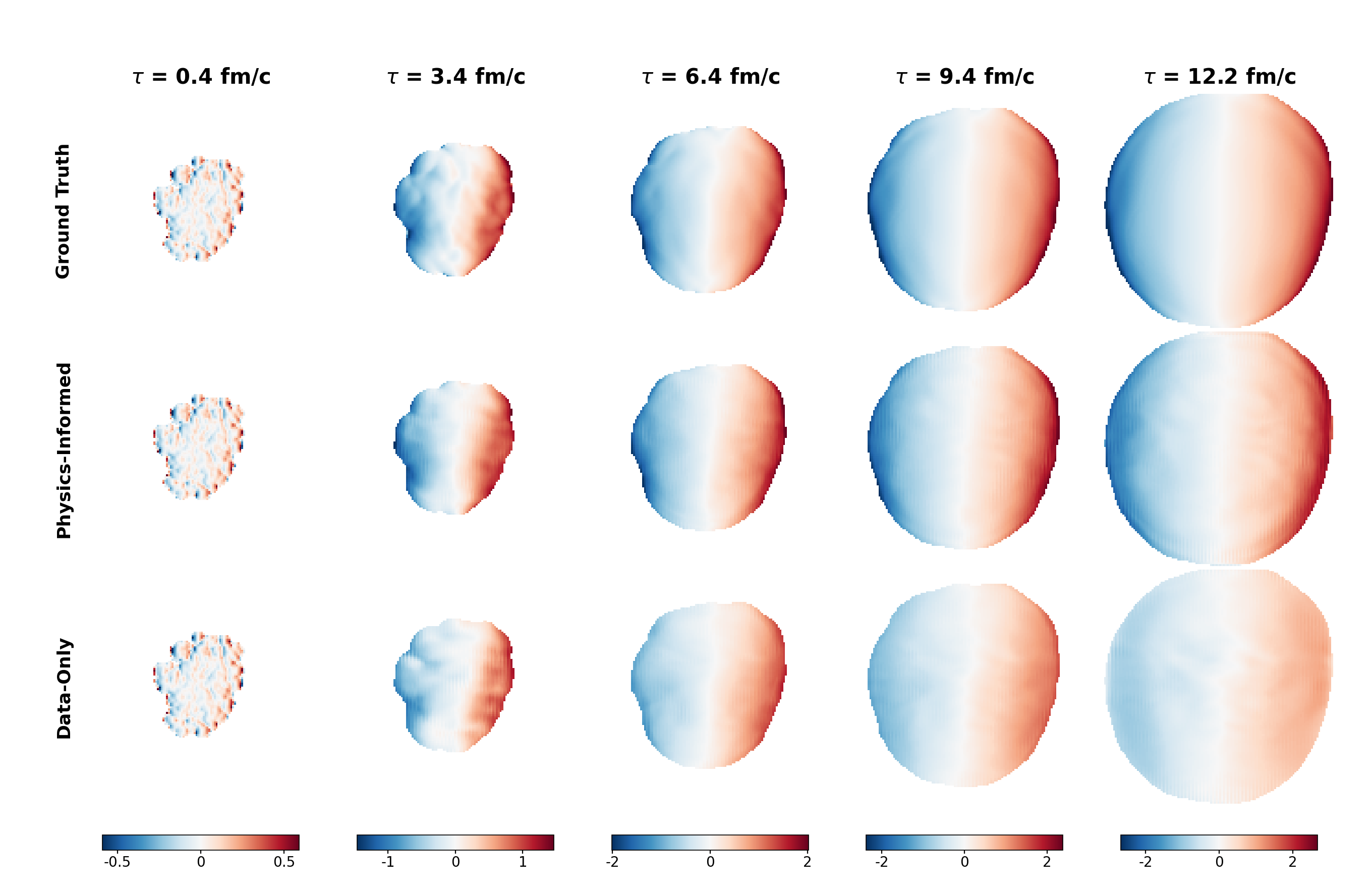} \\
  \end{tabular}
  \caption{\label{fig:snapshots}Mid-rapidity slices of the energy density
  $\epsilon$ in GeV/fm$^3$ (top), the temperature $T$ in GeV (middle) and the
  transverse flow $u^x$ (bottom)
  predicted by TC-QGP at five proper times, for one event of the seen centrality class 0--5\% (left) and one event of the held-out centrality class 5--10\%
  (right). In each panel the rows show the ground truth (solver output) and
  the predictions with physics-informed and with data-only training. Each
  column has its own color scale. The physics-informed model stays closer to
  the ground truth in both classes. The difference between the two models is
  small in the seen class and grows in the held-out class, where the
  data-only model departs visibly from the ground truth.}
\end{figure*}

\paragraph{Accuracy.}
For each field we report the mean relative error (MRE) in physical units, averaged
over the output frames,
\begin{equation}
  \mathrm{MRE}_k = \frac{1}{N_\tau}\sum_{t=1}^{N_\tau}
                   \frac{\sum_{\mathbf{x}\in\mathcal{A}_t}
                         |\hat f^{\,k}_t - f^{k}_t|}
                        {\sum_{\mathbf{x}\in\mathcal{A}_t}|f^{k}_t|},
\end{equation}
where $k$ runs over the ten predicted fields and over $T$ and $P$.
We evaluate $\mathrm{MRE}_k$ per event and then average it over the
validation events of a class. The value for the seen or the held-out classes
is the mean of the per-class values, so every class has the same weight.
For both the prediction and the ground truth,
$T$ and $P$ are obtained from $\epsilon$ through the equation of state. The
region $\mathcal{A}_t$ is the fireball, $\epsilon>10^{-3}$~GeV/fm$^3$, in the
solver output. We summarize a model with two means of $\mathrm{MRE}_k$. The
first, $\mathrm{MRE}_{\rm ideal}$, runs over the six fields of
the ideal part, $\epsilon$, $T$, $P$, $u^x$, $u^y$ and $\tau u^{\eta}$. The
second, $\mathrm{MRE}_{\rm visc}$, runs over the six viscous
fields, the five shear components and the bulk pressure. Both means are
formed per event, before the average over events.
Seen and held-out classes are reported separately.

\paragraph{Cost.}
We report the parameter count, the inference time per event, the peak
inference memory and the training time per epoch on the
same hardware, and compare the inference time with the 10 core-hours per event of \MUSIC{}.

\section{Results}
\label{sec:results}

\subsection{Field-level accuracy}
\label{sec:res_acc}

\begin{table}[t]
  \caption{\label{tab:mre}Relative error $\mathrm{MRE}_k$ in percent over the
  fireball, averaged over the seen classes (top) and over the held-out
  classes (bottom).
  $\mathrm{MRE}_{\rm ideal}$ and
  $\mathrm{MRE}_{\rm visc}$ are the means over the ideal fields
  and over the viscous fields.
  +PI denotes physics-informed training.}
  \begin{ruledtabular}
  \begin{tabular}{lcccc}
    Field & FNO & FNO+PI & TC-QGP & TC-QGP+PI \\
    \colrule
    \multicolumn{5}{l}{\textbf{Seen classes}} \\
    $\epsilon$        & 15.76 & 14.60 & 9.73 & 7.74 \\
    $T$               & 6.37 & 5.28 & 4.36 & 2.93 \\
    $P$               & 15.00 & 14.12 & 9.24 & 7.67 \\
    $u^x$             & 20.52 & 17.40 & 12.91 & 11.93 \\
    $u^y$             & 23.06 & 20.68 & 13.84 & 12.75 \\
    $\tau u^{\eta}$   & 43.23 & 35.00 & 29.69 & 23.29 \\
    \colrule
    $\mathrm{MRE}_{\rm ideal}$ & 20.66 & 17.85 & 13.30 & \textbf{11.05} \\
    $\mathrm{MRE}_{\rm visc}$  & 70.38 & 58.58 & 34.13 & \textbf{30.09} \\
    \hline\hline
    \multicolumn{5}{l}{\textbf{Held-out classes}} \\
    $\epsilon$        & 24.51 & 15.24 & 14.72 & 8.46 \\
    $T$               & 9.75 & 5.59 & 6.17 & 3.13 \\
    $P$               & 23.10 & 14.63 & 14.25 & 8.33 \\
    $u^x$             & 31.61 & 18.52 & 19.98 & 12.96 \\
    $u^y$             & 33.23 & 20.72 & 21.40 & 12.96 \\
    $\tau u^{\eta}$   & 63.15 & 35.92 & 45.24 & 24.09 \\
    \colrule
    $\mathrm{MRE}_{\rm ideal}$ & 30.90 & 18.44 & 20.29 & \textbf{11.66} \\
    $\mathrm{MRE}_{\rm visc}$  & 92.04 & 59.66 & 42.25 & \textbf{31.57} \\
  \end{tabular}
  \end{ruledtabular}
\end{table}

Overall, TC-QGP with physics-informed training is the most accurate. On the
seen classes, its $\mathrm{MRE}_{\rm ideal}$ is 11.1\%, against 20.7\% for the
data-only FNO, with 7.7\% in $\epsilon$ and 2.9\% in $T$ (upper block of
Table~\ref{tab:mre}). TC-QGP is more accurate than the FNO in every ideal
field and in the viscous fields on average, with either training. With data-only training, TC-QGP lowers
$\mathrm{MRE}_{\rm ideal}$ by about a third and halves
$\mathrm{MRE}_{\rm visc}$ compared with the FNO baseline. For both
architectures, with either training, the error is larger in the viscous fields
than in the ideal ones. This is expected, because the viscous stresses are driven by gradients of the flow velocity. They vary on shorter length scales than the ideal fields and change sign across the fireball, so small errors weigh more in their relative error. Among the ideal fields, most of the
error is in the flow, above all in the longitudinal component
$\tau u^{\eta}$. Among the thermodynamic fields, $P$ follows the error of $\epsilon$, and $T$, which varies more slowly with $\epsilon$, has less than half of it.
\begin{figure}[t]
  \centering
  \includegraphics[width=\columnwidth]{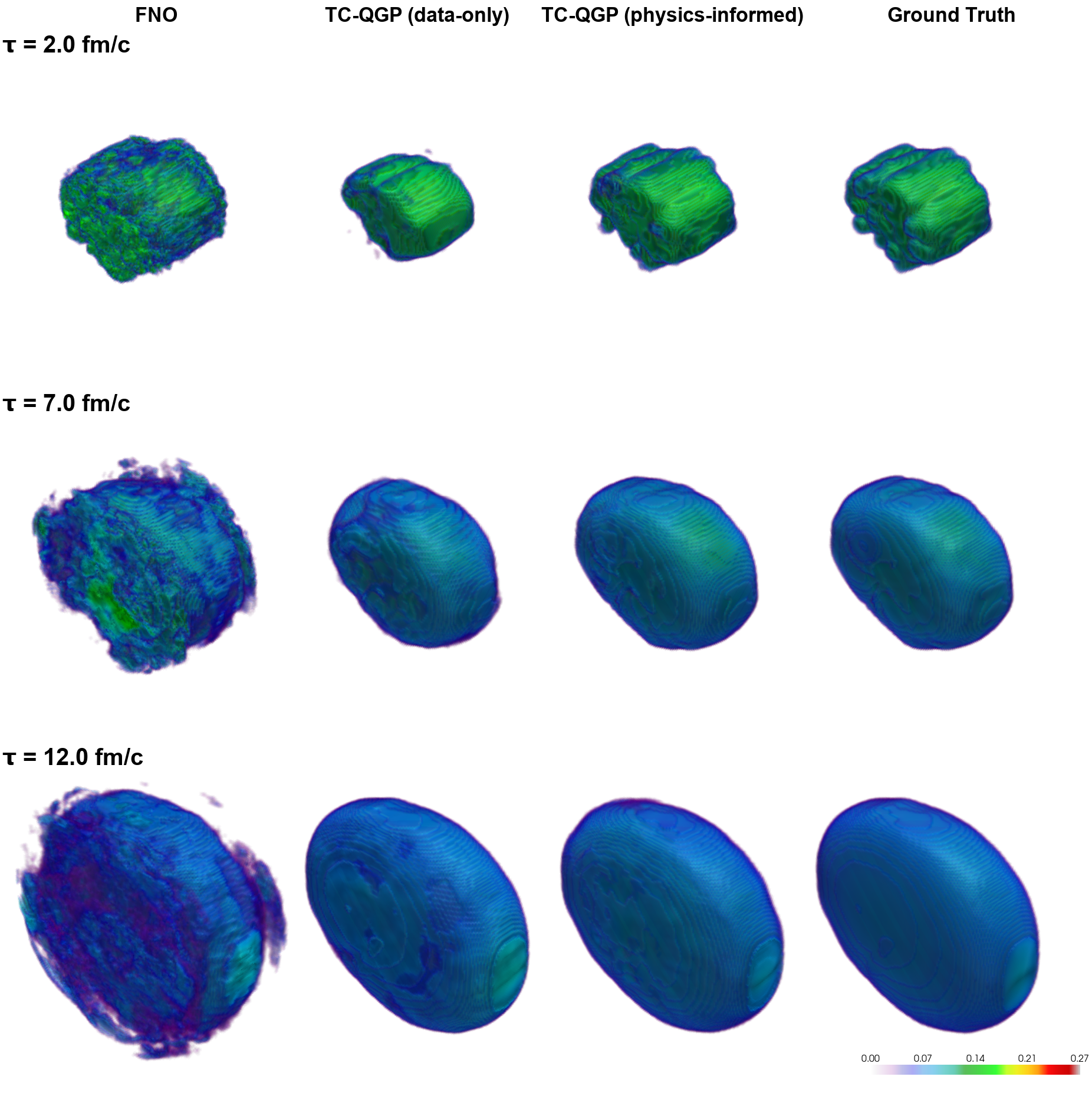}
  \caption{\label{fig:viz3d}Temperature $T$ in GeV in 3D for one event of the
  held-out centrality class 5--10\% at $\tau=2$, $7$ and $12$~fm/$c$ (top to
  bottom). The columns show the FNO, TC-QGP with data-only and with
  physics-informed training, and the ground truth. The FNO leaves artifacts
  around the fireball at every time shown, whereas TC-QGP is nearly free of
  them with either training.}
\end{figure}
Physics-informed training improves both architectures on the seen classes,
by about 14--17\% in $\mathrm{MRE}_{\rm ideal}$. For TC-QGP, the gain is 17--33\% in $\epsilon$, $T$, $P$ and $\tau u^{\eta}$ and about 8\% in the
transverse flow. On the seen classes, the architecture matters more than the training objective. The data-only TC-QGP is still more accurate than the physics-informed FNO, and with
physics-informed training applied to both, TC-QGP remains about 38\% more
accurate.

Figure~\ref{fig:snapshots} shows TC-QGP for one event of the seen class with centrality of 0--5\% and one event of the held-out class with centrality of 5--10\%. Both trainings reproduce the outline of the fireball and its expansion over the whole evolution. In the seen event, the two predictions are close to each other and to the ground truth. The held-out event is discussed in Sec.~\ref{sec:res_gen}.

The two architectures also differ visibly at the edge of the fireball. In the held-out event of Fig.~\ref{fig:viz3d}, the FNO leaves
spurious structure in the periphery at every proper time shown, whereas
TC-QGP, with either training, shows no such artifacts around the fireball.
This is consistent with the role of its gated mask, which is designed to suppress the
spurious values that spectral layers leave in the vacuum
(Sec.~\ref{sec:tcqgp}).

\subsection{Generalization to held-out classes}
\label{sec:res_gen}

\begin{table}[t]
  \caption{\label{tab:heldout}$\mathrm{MRE}_{\rm ideal}$ in percent per centrality class. Shaded rows are the held-out classes. Data-only training leaves a large error gap between the seen and held-out classes, while physics-informed training (+PI) nearly closes it.}
  \begin{ruledtabular}
  \begin{tabular}{lcccc}
    Class & FNO & FNO+PI & TC-QGP & TC-QGP+PI \\
    \colrule
    0--5\%       & 17.87 & 15.90 & 12.11 & 10.14 \\
    \shaderow
    5--10\%      & 28.50 & 17.41 & 19.70 & 11.38 \\
    10--20\%     & 17.28 & 15.29 & 11.86 & 9.87 \\
    \shaderow
    20--30\%     & 28.60 & 17.47 & 19.25 & 11.06 \\
    30--40\%     & 21.65 & 18.56 & 13.70 & 11.36 \\
    \shaderow
    40--50\%     & 35.58 & 20.44 & 21.92 & 12.56 \\
    50--60\%     & 25.83 & 21.62 & 15.53 & 12.81 \\
  \end{tabular}
  \end{ruledtabular}
\end{table}

\begin{figure*}[t]
  \centering
  \includegraphics[width=0.89\textwidth]{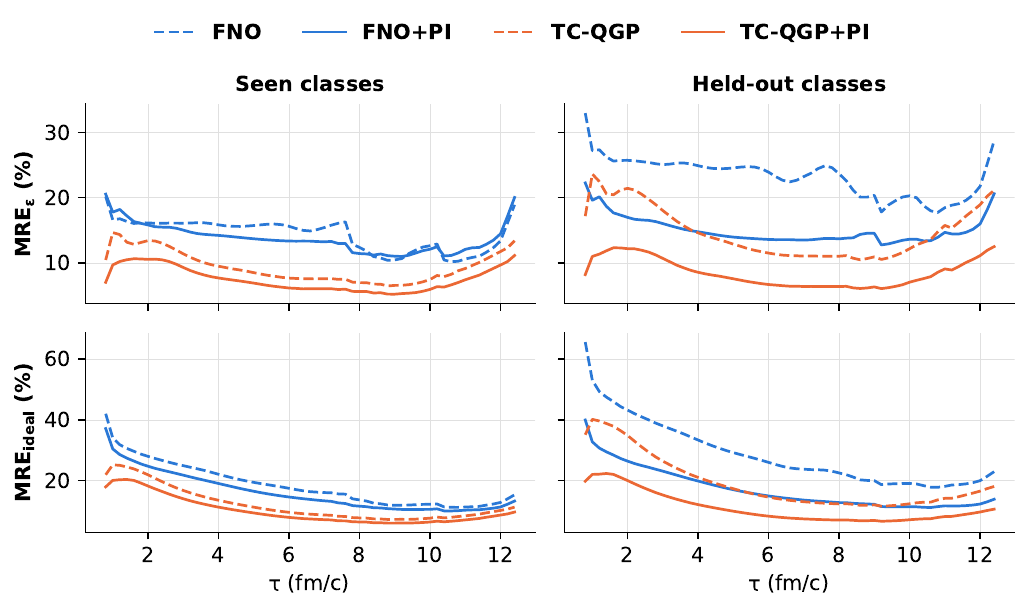}
  \caption{\label{fig:mre_tau}Relative error versus proper time for the
  energy density, $\mathrm{MRE}_\epsilon$ (top), and for the ideal fields,
  $\mathrm{MRE}_{\rm ideal}$ (bottom), averaged over the seen (left) and the
  held-out (right) classes. At each $\tau$ the average runs over the classes whose events are still evolving.
  Data-only training (dashed) leaves a large error gap between the seen and
  held-out classes over the whole evolution, while physics-informed training
  (+PI, solid) nearly closes it.}
\end{figure*}

Overall, physics-informed training improves the generalization of both
architectures to the held-out classes. It nearly closes the error gap
between the seen and held-out classes, while data-only training leaves a large
gap. For TC-QGP, physics-informed training lowers the held-out error from
20.3\% to 11.7\% in $\mathrm{MRE}_{\rm ideal}$ and from 42.3\% to 31.6\% in
$\mathrm{MRE}_{\rm visc}$ (Table~\ref{tab:mre}).
Figure~\ref{fig:snapshots} also shows this trend. Unlike in the seen event
(left), only physics-informed training stays close to the ground truth in the
held-out event (right). The data-only prediction loses the shape and position
of the hot region and underestimates the transverse flow $u^x$.

On the seen classes, both trainings work comparably well. On the held-out
classes, which the models do not see in training, the data-only models degrade
substantially, and $\mathrm{MRE}_{\rm ideal}$ rises to about 1.5 times its
value on the seen classes for both architectures (Table~\ref{tab:mre}). The models fail to interpolate. The
held-out classes lie between seen classes in the size and temperature of the fireball, yet every held-out class has a larger error than both of its seen neighbors (Table~\ref{tab:heldout}). This gap is not confined to particular
fields, since every field degrades by a similar factor. For every model the
largest error among the seen classes is in the most peripheral class,
50--60\%.

Physics-informed training largely prevents this degradation. The
physics-informed loss is evaluated only on training events of the seen
classes, so this gain does not come from exposure to the held-out classes.
The architecture also matters, on seen and held-out classes alike. The two
effects add up. Even with physics-informed training applied to both,
TC-QGP remains more accurate than the FNO in every class
(Table~\ref{tab:heldout}).

Figure~\ref{fig:mre_tau}
resolves the errors in proper time. Both models predict every frame
directly from the initial state rather than autoregressively
(Sec.~\ref{sec:operator}), so errors do not accumulate from frame to frame.
With data-only training the held-out curves of both architectures lie above the
seen ones over the whole evolution, not only at particular times. With
physics-informed training the held-out curves of the FNO stay close to the
seen ones, and those of TC-QGP nearly coincide with them. On the held-out
classes, physics-informed training lowers the error also before and after the
window of proper time in which the physics-informed loss is applied
(Sec.~\ref{sec:training}). 

\subsection{Computational cost}
\label{sec:res_cost}

\begin{table}[t]
\caption{Parameter count, inference time per event, peak inference memory, and training time per epoch, on one NVIDIA A100 (40 GB). +PI denotes physics-informed training.}
\label{tab:cost}
\begin{ruledtabular}
\begin{tabular}{lcccc}
Cost & FNO & FNO+PI & TC-QGP & TC-QGP+PI \\
\hline
Parameters (M) & 346.9 & 346.9 & 53.2 & 53.2 \\
Peak memory (GB) & 9.8 & 9.8 & 5.9 & 5.9 \\
Training (h/epoch) & 5.18 & 5.44 & 0.82 & 1.10 \\
Inference (s/event) & 4.13 & 4.13 & 0.96 & 0.96 \\
\end{tabular}
\end{ruledtabular}
\end{table}

Table~\ref{tab:cost} lists the cost of the four models. The FNO predicts
a full event in 4.13~s and TC-QGP in 0.96~s on a single NVIDIA A100 GPU. 
TC-QGP has 53.2 million parameters against 346.9 million for the FNO, a
factor of about 6.5 fewer. It also needs less GPU memory at inference, 5.9~GB
against 9.8~GB, and about a sixth of the training time per epoch.
The physics-informed loss changes neither the parameter count nor the
inference time, because it enters only the training objective. Its cost is
in training alone. The time per epoch rises from 5.18 to 5.44~h for the
FNO, about 5\%, and from 0.82 to 1.10~h for TC-QGP, about 34\%.

For comparison, \MUSIC{} takes about 10 core-hours per event on one CPU core. GPU
implementations of 3+1D viscous hydrodynamics, such as GPU-VH~\cite{Bazow:2016yra}
and CLVisc~\cite{Pang:2018zzo}, report speedups of about 60 to 100 over serial
execution of the same algorithm. Taking these factors as a rough guide, TC-QGP would
remain more than two orders of magnitude faster per event than a GPU-accelerated
solver. A fair comparison requires an optimized hydrodynamic solver run on the same
accelerator, which is beyond the scope of this work.
\section{Conclusion}
\label{sec:conclusion}

We have built neural-operator surrogates for the 3+1D viscous hydrodynamic
stage of heavy-ion collisions and trained them on event-by-event
3D-Glauber+\MUSIC{} Au+Au events at $\sqrt{s_{NN}}=200$~GeV. TC-QGP encodes the
initial state once and decodes every proper-time frame from a decoder
conditioned on $\tau$ and on centrality, with a gated mask for the moving
edge of the fireball. A full-rank FNO trained under the same conditions
serves as the baseline. Both predict the ten hydrodynamic fields of a full
event in one to four seconds on one GPU, against about ten core-hours for
the solver on one CPU core; a like-for-like comparison with a GPU-accelerated solver is left to future work. On the fireball of the seen classes the best model, TC-QGP
with physics-informed training, reaches a relative error of 7.7\% in the
energy density and about 12--13\% in the transverse flow. On the centrality
classes held out from training its errors stay close to these, whereas the errors of the data-only models grow by about half.

For physics informed training, we added to the training objective the residual of the energy component of $D_\mu T^{\mu\nu}=0$ in Milne coordinates. The term is evaluated only on seen classes, yet it markedly improves generalization to the held-out classes. Physical constraints thus help a surrogate interpolate in its conditioning variables, which is the property a surrogate for Bayesian inference needs. TC-QGP is more accurate than the FNO on seen and held-out classes alike, with or without this term.

Several extensions follow directly from this work. The two architectures
are compared here as full models, and an ablation will separate the
contributions of the individual components of TC-QGP. The physics-informed
loss can be extended from the energy component to the momentum components of
$D_\mu T^{\mu\nu}=0$. Conditioning on $\eta/s$ and $\zeta/s$, which are fixed
here, is a natural extension of the conditioning of TC-QGP and of the input
channels of the FNO, and is needed for Bayesian inference. Running
particlization and the hadronic afterburner on the predicted fields, and computing hard probes on the predicted evolution, will
validate the surrogate on final-state observables. These are the next steps
toward a surrogate that can replace the hydrodynamic stage in global analyses
of heavy-ion data.

\section*{Acknowledgments}

This work was supported by the Laboratory Directed Research and Development
program of Brookhaven National Laboratory under project No.~26-46. This
research used resources of the National Energy Research Scientific Computing
Center (NERSC), a Department of Energy Office of Science User Facility, supported by the Office of Science of the U.S. Department of Energy under Contract No.~DE-AC02-05CH11231 using NERSC award NP-ERCAP0036787.
This work is supported by the U.S. Department of Energy, Office of Science, Office of Nuclear Physics, under DOE Contract No.~DE-SC0012704 and within the framework of the Saturated Glue (SURGE) Topical Theory Collaboration (B.P.S.) and Award No.~DE-SC0021969 (C.S.). C.S. acknowledges a DOE Office of Science Early Career Award.

\bibliography{prx_refs}

\end{document}